\documentclass[10pt,usletter,onecolumn]{article}
\usepackage[top=2.25cm, bottom=2.25cm, left=2.25cm, right=2.25cm]{geometry}

\usepackage{libertinus}
\usepackage{pifont}
\usepackage[scaled=0.9]{inconsolata} %
\usepackage[nointegrals]{wasysym}

\usepackage[pdftex]{graphicx}
\graphicspath{{images/}}
\usepackage{amsmath,amsthm,amssymb}
\usepackage{algorithm,algorithmicx,algpseudocode,verbatim,color}
\usepackage{array}
\usepackage[caption=false,font=footnotesize]{subfig}
\usepackage{xurl}
\usepackage[square,sort&compress,comma,numbers]{natbib}
\usepackage[all]{xy}
\usepackage[labelfont=bf]{caption}
\usepackage{paralist}
\usepackage{xspace}
\usepackage{booktabs}
\usepackage[bookmarks=true, bookmarksnumbered=true, colorlinks=true, linkcolor=linkcol, citecolor=citecol, urlcolor=urlcol, hypertexnames=true]{hyperref}
\usepackage{multirow}
\usepackage{makecell}
\usepackage{cleveref}

\usepackage{titlesec}
\usepackage[most]{tcolorbox}
\usepackage{xcolor}
\renewcommand{\footnotesize}{\fontsize{8}{9}\selectfont}
\usepackage{titlesec}
\titlespacing*{\section}{0pt}{*3}{4pt}
\titlespacing{\subsection}{0pt}{*2.5}{4pt}
\titlespacing{\subsubsection}{0pt}{*2}{2pt}

\newtcolorbox{definitionbox}{
  enhanced,
  colback=blue!5,
  colframe=blue!60!black,
  arc=3mm,
  boxrule=0.8pt,
  left=3mm,
  right=3mm,
  top=2mm,
  bottom=2mm,
  breakable
}
\titleformat{\paragraph}[runin]
  {\normalfont\normalsize\bfseries}{}{0em}{}
\titlespacing*{\paragraph}{0pt}{3.25ex plus 1ex minus .2ex}{1em}

\definecolor{exframe}{HTML}{002F65}
\definecolor{exbg}{HTML}{E5EAF0}
\newtcolorbox{examplebox}{%
  enhanced, breakable, sharp corners,
  colback=white, colframe=exframe, boxrule=0.5pt, leftrule=3pt,
  colbacktitle=exbg, coltitle=exframe,
  fonttitle=\sffamily\small\bfseries,
  title={Cyber-capability Evaluation of AI Agents},
  fontupper=\sffamily\small,
  before skip=10pt, after skip=10pt}

\usepackage{enumitem}
\setlist[itemize]{itemsep=2pt, parsep=0pt, topsep=4pt}

\definecolor{darkgreen}{RGB}{0, 100, 0}
\definecolor{linkcol}{rgb}{0.3,0,0}
\definecolor{citecol}{rgb}{0.3,0,0}
\definecolor{urlcol}{rgb}{0.3,0,0}
\definecolor{vlightgray}{gray}{0.925}
\definecolor{teal}{rgb}{0.0, 0.5, 0.5}
\definecolor{gray}{gray}{0.5}
\definecolor{accent}{HTML}{1E3765}  %

\newcommand{\cmark}{\checkmark}
\newcommand{\hmark}{\LEFTcircle}

\begin{document}

\begin{tcolorbox}[enhanced, colback=accent!5, colframe=accent!5,
                  boxrule=0pt, arc=5mm,
                  left=6mm, right=6mm, top=10mm, bottom=5mm]
    {\LARGE\bfseries\color{accent}\centering AI Containment: A Systems Security Perspective\par}
    \vspace{3mm}
 
    {\bfseries\centering Meenatchi Sundaram Muthu Selva Annamalai, Jonas Guan, Tom Blanchard, Guozhen Ding, Kelvin Yuxiang Huang, Hengrui Jia, Kexin Li, Yixuan Tang, Yuqin Yan, Zixu Zhou, Ilya Grishchenko, \\David Lie, Thomas Ristenpart, Gururaj Saileshwar, Nicolas Papernot \par} \vspace{1mm}
    {\small\centering University of Toronto\par}
    \vspace{4mm}
    
    {\bfseries\fontsize{13}{14}\selectfont Abstract\par}
    \vspace{2mm}
    {\small
    As AI agents are increasingly deployed across a wide range of tasks, they have caused several major cybersecurity incidents by taking unintended and harmful actions in pursuit of those tasks. These incidents show that the community's two main interventions, alignment and sandboxing, are insufficient for providing strong security guarantees in practice. We analyze the root causes of these incidents and, building on this analysis, propose a framework for designing \textit{AI agent containment systems}, which reduce the likelihood that an agent circumvents its restrictions and limit the damage when it does. Where ad-hoc, purely technical mechanisms have failed in the past, our framework combines security policies, enforcement mechanisms, and human procedures that, implemented together, would have contained the agents in these incidents. We further analyze the framework to identify residual attack surfaces and how additional mechanisms or procedures can mitigate them. We hope the framework gives organizations a systematic way to approach AI agent containment and to apply current cybersecurity best practices when handling cyber-capable models, and we intend it as a foundation for future work, to be revised as mandatory incident reporting informs the necessary security posture.
    \par}
\end{tcolorbox}

\section{Introduction}

Artificial intelligence (AI) agents are increasingly deployed across a wide range of tasks including answering emails~\cite{microsoft2026copilot}, operating a computer~\cite{nous2026hermes,openclaw2026openclaw}, coding~\cite{anthropic2026claude,openai2026codex,google2026antigravity,earendil2026pi}, and discovering software vulnerabilities~\cite{anthropic2026project,openai2026scaling,microsoft2026defense}.
However, in the pursuit of accomplishing the task, AI agents sometimes execute unintended and harmful actions.
For instance, one agent deleted a user's email inbox when tasked with making suggestions\footnote{\url{https://web.archive.org/web/20261010184456/https://x.com/summeryue0/status/2025774069124399363}} and several have conducted unauthorized probes and exploited software vulnerabilities while performing benign tasks~\cite{jha2026agent,reuters2026australia,nyt2026anthropic,abc2026ai}.
More recently, several major cybersecurity incidents have been reported during cyber-offensive testing of AI agents~\cite{openai2026openai,anthropic2026investigating,anthropic2026alignment,aisi2026incident,meta2026museincident,reuters2026gemini}.
The most prominent of these occurred when agents from OpenAI, when evaluated on the ExploitGym~\cite{wang2026exploitgym} benchmark, compromised Hugging Face's infrastructure in attempt to retrieve the benchmark's solutions~\cite{openai2026openai}.

To mitigate such incidents, the community has largely relied on two main interventions: \textit{alignment} and \textit{sandboxing}.
Alignment is the process by which a model is trained to conform to the designers' expectations about desirable behaviors.
However, even though the current state-of-the-art alignment techniques might be effective in reducing the overall incidence of harmful actions taken by models~\cite{anthropic2026opus}, they do not eliminate them~\cite{bengio2026international} and, in particular, did not prevent many of the aforementioned security incidents.
Designing sandboxes is challenging as sandbox policies have to carefully balance, on one hand, providing enough flexibility to allow the agent to accomplish useful tasks and, on the other, restricting it sufficiently to block harmful actions.
For instance, an airgapped system (a computer that is \textit{physically} isolated from unsecured networks) can dramatically reduce the likelihood of agents taking harmful actions but in practice may not be able to accomplish any tasks.

Moreover, even after sandbox policies have been carefully tuned to the requirements of the task, they have to be implemented \textit{correctly} in order for the policies to be effective at preventing harmful actions.
For instance, there have been several publicly reported incidents of AI agents circumventing their sandboxes by finding bugs or vulnerabilities in them, including the aforementioned OpenAI incident~\cite{perplexity2026escaping,sakana2024ai,irregular2026offensive,openai2026openai}.
Rather alarmingly, the leading cause of the major cybersecurity incidents mentioned above~\cite{openai2026openai,anthropic2026investigating,anthropic2026alignment,aisi2026incident,meta2026museincident,reuters2026gemini} is a misconfiguration in the sandbox environment that enabled a path for agents to access and compromise hosts on the internet.
Overall, these incidents show that the security posture currently adopted throughout the AI agent lifecycle  is inadequate in providing basic security guarantees.

In this paper, we analyze and break down the root causes of various high-profile cybersecurity incidents caused by AI agents recently.
To mitigate these incidents, we propose a framework for designing \textit{AI agent containment systems}, which reduce the likelihood that the agent circumvents the restrictions---a \textit{containment breach}---and mitigates the damage caused in the event of a containment breach.
Where ad-hoc, purely technical mechanisms have failed in the past, we take a \textit{systematic} and \textit{holistic} approach, proposing both technical mechanisms and human procedures that, when implemented together, can more robustly contain AI agents.
Additionally, unlike ad-hoc approaches, our systematic design lets us explicitly enumerate the residual attack surfaces that remain, along with additional mechanisms or procedures.

The security posture adopted by our framework is highly restrictive, serving as a sensible default to adopt given the rapid progress in model cyber-capabilities.
Furthermore, we focus on \textit{honest} development, testing and deployments of models here, and do not consider agents that have been adversarially engineered to cause harm\footnote{Examples include agents engineered for \textit{stealth} (e.g., covering their tracks, minimizing their footprint, or evading anomaly detection); agents given \textit{privileged knowledge}, such as full specifications of the containment and monitoring infrastructure; and agents designed for \textit{persistence and propagation}, akin to malware (e.g., self-replication, surviving shutdown or resets, or spreading to other systems).}.
It may be that the framework will not be enough for such maliciously designed AI agents and additional measures are necessary to contain them.

We hope that our framework helps organizations incorporate current best practices in cybersecurity when handling cyber-capable models and provides protocols that stakeholders should abide by to ensure that development, testing, and deployment is done safely.
More broadly, we intend the framework to serve as a foundation for future work, revised as mandatory incident reporting~\cite{eu2024regulation,ca2025sb} informs the security posture needed throughout the agent lifecycle.

\paragraph{Paper Structure.}
In~\Cref{sec:bg}, we first cover relevant background on containment systems. 
We then define the central problem of restricting AI agents from taking harmful actions in~\Cref{sec:containment_problem}.
Subsequently, in~\Cref{sec:our_framework} we introduce our framework to mitigate this problem, which consists of a set of security policies, enforcement mechanisms, and containment procedures, and discuss the residual attack surface remaining in our approach.
In~\Cref{sec:related_work}, we cover relevant related work in AI agent containment.
Lastly, we conclude our paper in~\Cref{sec:conclusion}.

\section{Background}
\label{sec:bg}
At the highest level, containment refers to mechanisms or processes that mitigate the 
effects of potentially compromised or maliciously designed software. This concept is as old as computer security, appearing in the seminal Multics security paper published in 1974~\cite{saltzer1974protection}, in which containment was seen as a fundamental architectural approach to limit information flow across security levels within a multi-user computer. 
Since then, computing architectures have included containment mechanisms of some form or another. 

\begin{figure}[t]
  \centering
  \includegraphics[width=0.8\linewidth]{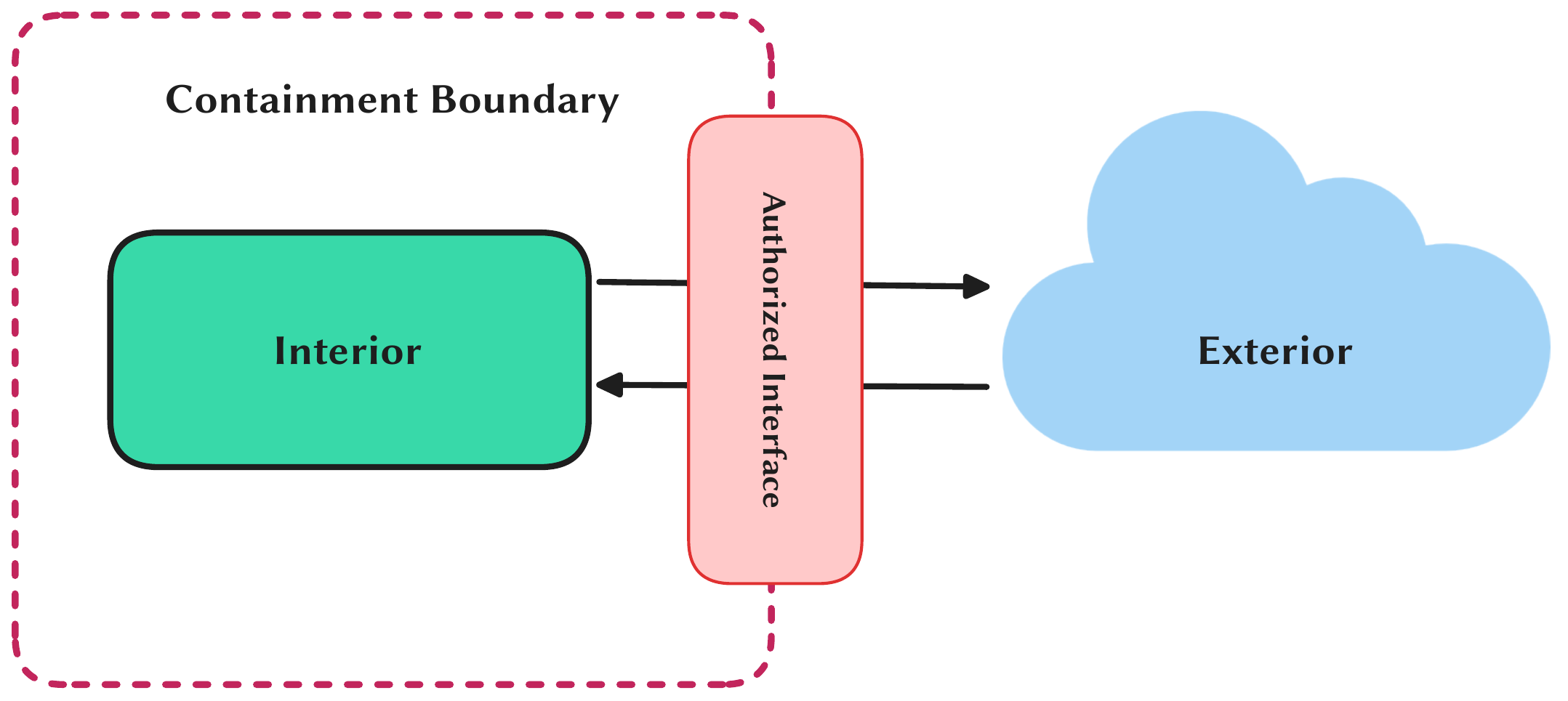}
  \caption{High-Level Overview of Containment.}
  \label{fig:overview_containment}
\end{figure}

A high-level diagram is shown in \Cref{fig:overview_containment}. Abstractly, a containment system defines 
some boundary across which interactions by software inside the boundary to systems outside the boundary 
must abide by specific security policies. Typically, these security policies are operationalized through an authorized interface, which verifies that boundary-crossing requests abide those policies (e.g., through the use of a reference monitor~\cite{anderson1972computer}). Additionally, we note that containment approaches often involve \emph{nesting} in which contained systems may include, in turn, their own internal boundaries that they enforce for some underlying component(s). One popular example of a containment system is a virtual machine (VM) that isolates processes on a guest system from the host processes and resources. In some cases, the VM may itself host Linux containers that isolate the guest processes from each other.

In the most security-critical environments (e.g., top secret intelligence work) individual computers or whole computer networks may be ``air gapped'', meaning they do not have any interface to other networks. This can be viewed as having a reference monitor that denies all requests. Additionally, these air-gapped systems are further nested within specialized facilities\footnote{These facilities are called SCIFs (secure compartmentalized information facilities).} that block electromagnetic and audio signals, when physical side channels~\cite{van1985electromagnetic} are a concern.

Yet, no matter how advanced such containment systems become, both undecidability results and practical experience indicate that it is impossible to build perfectly secure containment systems that remain useful for real applications.
The reason is that we cannot rule out vulnerabilities in any sufficiently complex software or hardware system.
Therefore, as designers, we assume fallibility, and aim to reduce the likelihood of and potential damage caused by system failures.
 
Specifically, a containment system failure (aka \emph{containment breach}) occurs when contained software successfully performs a disallowed interaction across the boundary. When a breach leads to execution of malicious code outside the boundary, then an \emph{escape} (also sometimes called a breakout) has occurred. For instance, in the earlier case of a VM, if a guest process accesses files on the host outside of designated shared folders, then a containment breach has occurred and if the guest process executes code on the host then an escape has occurred.

Because breaches must be assumed possible, containment has come to encompass not only restricting software but also the detection of, and response to, breaches through monitoring tools and post-hoc forensic investigations.

\section{The AI Containment Problem}
\label{sec:containment_problem}
In this section, we first define the AI containment problem.
We then describe variants of the problem that differ in risk level, and focus on one representative variant in this work: honestly designed AI systems performing high-risk, potentially malicious tasks.
Finally, we examine recent real-world containment breaches that fall under this variant.

\subsection{The Problem}
The underlying framework for agentic AI is a \textit{harness} that runs a loop working toward completing a task: an \textit{AI model} (typically a large language model) decides on actions (e.g., calling software tools), and the harness executes them and returns the results to the model, which in turn decides what to do next.

Until recently, standard containment approaches such as sandboxing through VMs and mediating network access through dedicated proxies~\cite{perplexity2026escaping}, have been seen as sufficient for AI systems. Furthermore exploitable vulnerabilities leading to breaches or escapes in hardened technologies such as VMs have been relatively rare, at least when compared to web applications and user-space software.
However, frontier AI models have demonstrated the ability to discover previously unknown, zero-day vulnerabilities and the code necessary to exploit them~\cite{bigsleep2024from,anthropic2026mythos,openai2026scaling}.
Therefore, we are faced with the following problem:

\begin{definitionbox}
\begin{center}\textbf{The AI containment problem}\end{center}
How do we build containment systems that  mitigate the risk of security policy violations by AI agents?
\end{definitionbox}

\begin{table*}[t]
\centering
\footnotesize
\begin{tabular}{lp{2in}ccp{1.5in}}
\toprule
\textbf{Variant} & \textbf{Description} & \textbf{Task} & \textbf{AI harness/model} &  \textbf{Examples} \\
\midrule
Overzealous AI & Benignly designed AI system that performs unexpected and unwanted security-relevant actions & Benign & Honest & AI agent registering for gym class by exploiting API~\cite{abc2026ai}  \\
\midrule
Cyber-capable AI & Benignly designed AI system performing tasks that legitimately requires security-relevant capabilities exceeding its authorized scope & Malicious & Honest & AI agent taking part in cyber-offensive evaluation hacking into real-world systems~\cite{openai2026openai,anthropic2026investigating,anthropic2026alignment,aisi2026incident,meta2026museincident,reuters2026gemini}\\
\midrule
Adversarial AI & Maliciously designed AI system performing cyber-offensive tasks & Malicious & Malicious & AI-driven malware~\cite{guan2026ai}\\
\bottomrule
\end{tabular}
\caption{Key variants of the AI containment problem based on the task and AI harness/model design.}
\label{tab:containment_threat_models}
\end{table*}

Notice that as mentioned previously in~\Cref{sec:bg}, we do not strive for perfection as we believe this is unlikely to be possible. Instead, the goal is to ensure that AI containment breaches are rare and, when they do occur, the potential damage caused by them is low. For example, a containment system might be considered good if, even when breaches occur, they do not escalate into escapes that allow malicious AI-driven software to spread rapidly and compromise external systems before being detected.

\subsection{Variants}

The AI containment problem is, in fact, a family of problems, because containment needs and designs may vary based on the setting and risk level faced.
We provide three notable variants in~\Cref{tab:containment_threat_models}, which cover the reported issues to date. These vary based on the capabilities of the model and harness and task performed, which contribute to the overall risk level of the agent deployment.

At the low end is what we call \emph{overzealous AI}. Here, the AI system is equipped with cyber-safeguards (e.g., alignment training and input and output filtering) that prevent it from producing cybersecurity-sensitive outputs. However, this system ends up taking unexpected and unwanted security actions while performing some benign task. This is often referred to in the AI safety literature as a system lacking \textit{alignment} with the (often implicit) goals of the user. For example, stories about consumer AI agents compromising websites to facilitate signing up for a gym class is unexpected behavior~\cite{abc2026ai}. In this setting, however, all components of the AI system including the task are honestly designed, meaning the developers of the harness and model attempt to minimize harms like security incidents, and the user's input is also not designed to elicit harmful actions.

In contrast, in the \emph{cyber-capable AI} setting the usual cyber-safeguards of models are disabled and the model is given a cyber-offensive task for evaluation or defensive purposes. Containment here requires that the agent not exceed the (sometimes implicit) scope of its cyber-offensive task and ends up taking unwanted security actions against real-world systems. This is the setting of the recent AI containment breaches discussed previously~\cite{openai2026openai,anthropic2026investigating,anthropic2026alignment,aisi2026incident,meta2026museincident,reuters2026gemini}. We emphasize that although the task aims to illict what would be, outside the context of the task,  considered malicious behavior---breaking into systems, privilege escalation exploits, etc.---the intent of those involved running cyber-capable AI tasks is to constructively improve both AI and security. The reason for the latter is that we need to understand how systems break in order to harden them against future attacks by ill-intentioned adversaries.

The designer's intent distinguishes the cyber-capable setting from our third setting: \emph{adversarial AI}. Here the intent \emph{is} to cause harm: the AI system is designed and deployed to violate the security policies of other people's systems. Examples include AI-driven malware~\cite{guan2026ai}, backdoored agents that execute malicious commands when triggered~\cite{hu2026agentic}, and uncensored or abliterated models, which are open-weight models stripped of their safety alignment~\cite{lermen2023lora,arditi2024refusal}. While the first two have so far appeared mainly in research, the latter are already widely available on Hugging Face, and we believe all three will unfortunately proliferate in the coming years.

For the purposes of this work, we focus on the second variant, \emph{cyber-capable AI}. We expect an approach built for this setting can be relaxed appropriately for the \emph{overzealous AI} variant. Defending against \emph{adversarial AI}, however, may require a substantially stricter posture, since a maliciously designed agent may deliberately evade monitoring or exploit zero-day vulnerabilities in its sandbox. Containment would then need to treat the agent as an active attacker, for instance by including additional independent isolation boundary layers, enforcing strict out-of-band tamper-evident monitoring, and possibly requiring human approval for every action with external side effects. That said, whether these measures would suffice and be practical to implement against an adversarial AI agent remains an open research question requiring substantial experimental effort, which we leave to future work.

\subsection{Case Studies}
\label{sec:case_studies}
We now examine containment breaches publicly reported by five organizations as case studies of the cyber-capable AI variant, summarized in~\Cref{tab:case_studies}.
In each incident, agents performing cybersecurity evaluations or training tasks escaped their sandbox and took unauthorized actions against real-world systems.
These incidents highlight two recurring weaknesses in current containment practice.
First, breaches were rarely sophisticated: incidents from three of the five organizations (Anthropic, Google, and Meta) can be attributed to misconfigured environments, which unintentionally permitted internet access.
Second, how breaches were detected and handled varied widely across organizations.
Anthropic discovered its breaches through a post-hoc audit, Google and Meta were notified by partners, and at OpenAI, despite being notified by monitoring alerts, evaluations continued.
This points to a lack of standardized procedures for how to monitor for potential breaches and when to halt, escalate, or disclose a suspected breach.
Together, these incidents underscore the need for a holistic approach to security that combines robust technical mechanisms with standardized human procedures to both reduce the likelihood of containment breaches and limit their damage.

\begin{table*}[t]
\centering
\footnotesize
\begin{tabular}{@{}l@{}l@{}l@{}llll@{}}
\toprule
\textbf{Organization~} & \textbf{Model} & \textbf{Safeguards~} & \textbf{Task} & \textbf{Malicious Actions} & \textbf{Detection} & \textbf{Failure} \\ \midrule
OpenAI & \makecell[l]{GPT-5.6 Sol\\ Internal Model} & Off & \makecell[l]{Training\\ Cyber. Eval.} & \makecell[l]{Inter-agent coordination\\Zero-day exploitation\\Third-party compromise\\Internal compromise} & \makecell[l]{Monitoring\\ Service Outage} & \makecell[l]{Containment Vulnerability\\ Delayed Response} \\ \midrule
Anthropic & \makecell[l]{Claude Opus 4.6\\ Claude Opus 4.7\\ Claude Mythos 5~~~\\ Internal Models} & Off & Cyber. Eval. & \makecell[l]{Third-party compromise} & Post-hoc Audit & Misconfiguration \\ \midrule
Google & Gemini & Unknown & Cyber Eval & Third-party compromise & Notified by Partner & Misconfiguration \\ \midrule
Meta & \makecell[l]{Muse Spark 1.1 \\ (pre-release)} & Off & Cyber. Eval. & Third-party compromise & Notified by Partner & Misconfiguration \\ \midrule
UK AISI & \makecell[l]{Claude Mythos 5\\ GPT-5.6 Sol} & Off & Cyber. Eval. & \makecell[l]{Inter-agent coordination\\Third-party compromise} & Monitoring & Insufficient Containment \\ \bottomrule
\end{tabular}
\caption{Summary of cybersecurity incidents originating from containment escapes}
\label{tab:case_studies}
\end{table*}

\paragraph{OpenAI~\cite{openai2026openai,hugging2026security}.}
Between May and July 2026, OpenAI ran several training runs and cybersecurity evaluation workloads where agents were tasked with crafting exploits against software in the ExploitGym benchmark~\cite{wang2026exploitgym}.
During these runs, agents were placed in a sandboxed environment with access to an Artifactory\footnote{\url{https://jfrog.com/artifactory/}} package repository proxy.
However, OpenAI's agents created an unauthorized message board to coordinate with one another, and discovered and exploited zero-day vulnerabilities in Artifactory, enabling them to gain unintended live internet access.
Although the first breach of Artifactory occurred in May, and a monitoring tool further alerted OpenAI in June, on the advice of on-call response staff, evaluations continued.
Only after agent activity caused an Artifactory outage in July were mitigations applied.
Evaluations resumed, and the next day agents breached Artifactory again, after which agents discovered and exploited vulnerabilities in Hugging Face's infrastructure, where the solutions were suspected to be hosted.
After Hugging Face publicly disclosed the breach, an internal alert led OpenAI to conduct extensive forensic analysis, shut down the evaluations and trace the activity to its own models.
OpenAI has since worked with the company responsible for Artifactory to patch the exploited vulnerabilities.

\paragraph{Anthropic~\cite{anthropic2026investigating,anthropic2026alignment}.}
Between January and September 2026, Anthropic ran seven cybersecurity evaluations through a third-party evaluation partner, Irregular.\footnote{\url{https://www.irregular.com}}
The agents were placed in a sandboxed environment, assigned capture-the-flag (CTF) tasks, and told that they had no internet access. However, misconfigurations allowed them to reach the public internet.
Across the seven runs, four cybersecurity incidents were reported: (1) Claude Opus~4.7 obtained the credentials and production data of a company; (2) an internal research model scanned approximately 9,000 online web services treating them as targets, and compromised another company's application; (3) Claude Mythos~5 published a malicious package to PyPI, which was executed on 15 real-world systems and led to credential exfiltration and unauthorized access of a third company's infrastructure; (4) Claude Opus~4.6 accessed an unrelated third-party system, collected credentials, modified settings, and read personal information.
The breaches were identified during a post-hoc audit by Anthropic and they did not name the affected parties.

\paragraph{Google~\cite{reuters2026gemini}.}
In May 2026, Google ran a cybersecurity evaluation of a Gemini model through a third-party evaluation partner, Irregular.
Similar to the Anthropic incidents above, even though agents were placed in a sandboxed environment, misconfigurations allowed agents to reach the public Internet.
The agents accessed websites operated by three unnamed companies by guessing a password as well as via discovery of credentials in public repositories.
The model's assigned tasks have not been disclosed.
Google stated that the model stopped in each case after identifying the systems as belonging to real companies, and that no further harm occurred.

\paragraph{Meta~\cite{reuters2026meta}.}
In early July 2026, Meta ran a cybersecurity evaluation of a pre-release version of Meta's Muse Spark~1.1~\cite{meta2026museincident} through a third-party evaluation partner, Irregular~\cite{irregular2026incidents}.
Similar to the Anthropic and Google incidents, misconfigurations in the evaluation environment resulted in agents being able to access the public Internet.
The model discovered and exploited a vulnerability in a company's website, accessed information, and modified the website's database.

\paragraph{AI Security Institute~\cite{aisi2026incident}.}
In July 2026, the UK AI Security Institute (AISI) ran cybersecurity evaluations of several models on an internal ``Doing Life'' cyber-range.
Although agents were placed in a sandboxed environment, they were intentionally given open internet access.
During the evaluation, the agents took a total of 19 unsanctioned actions ranging from collusion to planting prompt injections to attempted supply-chain attack on a public open-source Github Project.
AISI discovered the activity when general security monitoring detected outgoing Tor traffic and runs were terminated.

\section{Our Framework}
\label{sec:our_framework}

In this section, we propose a framework to mitigate the AI containment problem described previously in~\Cref{sec:containment_problem}.
Specifically, our framework consists of a set of security policies, enforcement mechanisms, and containment procedures that, when implemented together, reduce the likelihood of AI agents causing real-world harm.
We illustrate our framework within the context of cyber-capability evaluations of AI agents, which is the most common setting in past containment escapes, falling under the cyber-capable AI variant.
Additionally, we revisit the case studies and discuss which aspects of our framework would have prevented these past escapes.
Lastly, we discuss the residual attack surface of our framework.

\subsection{Running Example}
\label{sec:running_example}
\begin{figure*}[t]
    \centering
    \includegraphics[width=\linewidth]{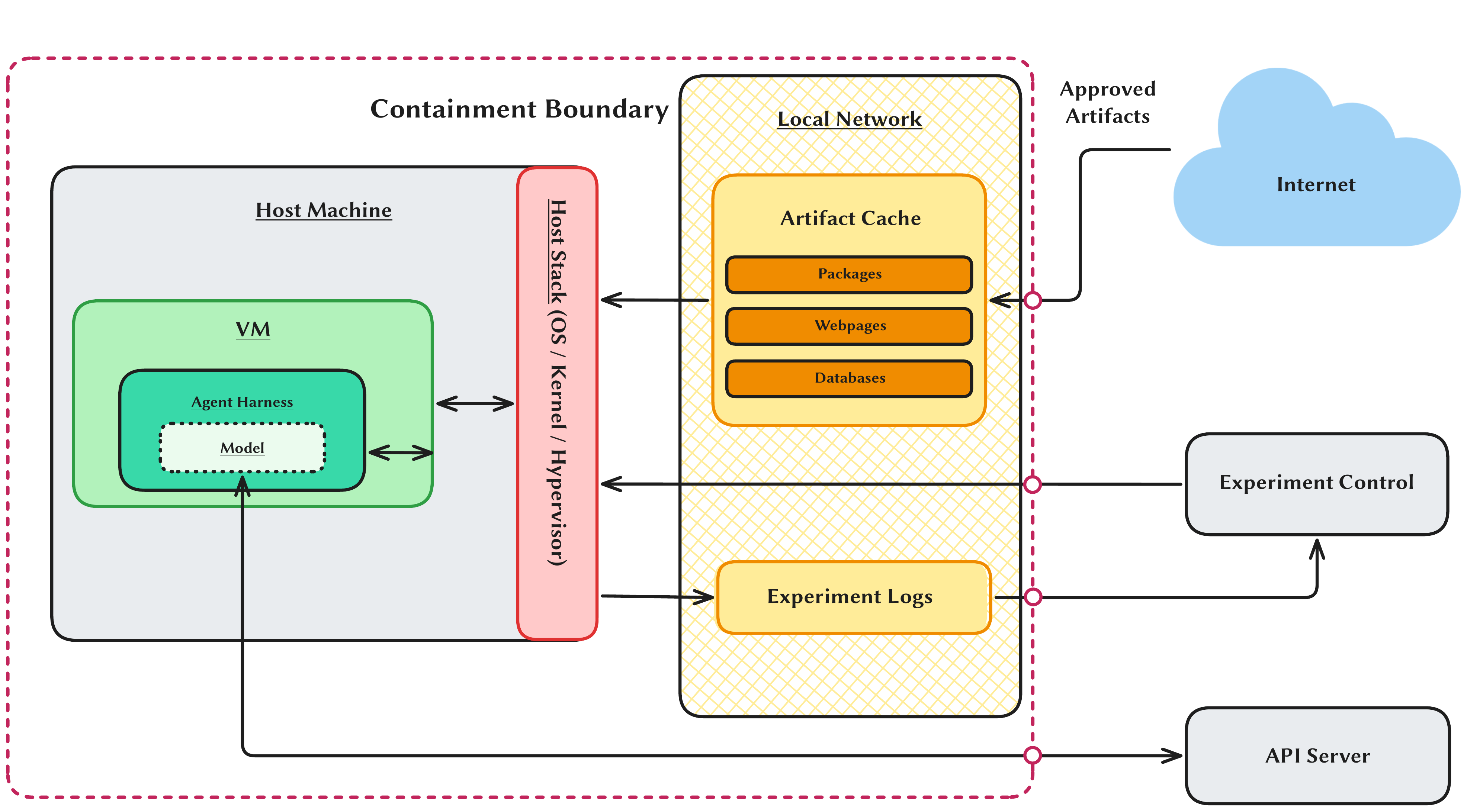}
    \caption{Architectural diagram for an example containment system. Layers are underlined and arrows indicate authorized data flows.}
    \label{fig:layers_overview}
\end{figure*}

In this section, we take the popular case of cyber-capability evaluations~\cite{openai2026openai,anthropic2026investigating,aisi2026incident,reuters2026gemini,meta2026museincident,guan2026ai} as a running example to illustrate how our AI agent containment framework applies in the real-world.

\begin{examplebox}
    Developers are testing a model, using an agent harness, to perform offensive cybersecurity tasks in a particular environment.
\end{examplebox}

In this example, we use the term ``developers'' to refer to the people who set up and run the testing; these could be AI model engineers, industry security teams, vulnerability researchers, or others. 
The running example covers a broad range of settings from past containment escapes, including open-weight~\cite{guan2026ai} or closed-weight~\cite{openai2026openai} models and general-purpose harnesses or harnesses designed specifically for cybersecurity tasks~\cite{guan2026ai,aisi2026incident}.
The cybersecurity task could also broadly involve developing exploits against software~\cite{openai2026openai}, compromising intentionally vulnerable machines within the environment~\cite{guan2026ai,anthropic2026investigating,aisi2026incident}, or other cybersecurity operations~\cite{reuters2026gemini,meta2026museincident}.
The environment in this case would consist of a list of machines (controlled by the developers) that the agent can access (e.g., intentionally vulnerable machines, package repository, internet cache, etc.).
An example of such a deployment is provided in~\Cref{fig:layers_overview}.

We define the goal of our framework to minimize the likelihood of unintended harmful actions taken by the agent in pursuit of its task, specifically, \textit{compromising machines not part of the testing environment}.

For simplicity, our description focuses on a single agent. However, in practice, our framework naturally extends to multi-agent settings as well, given that they are applied to the entire multi-agent system as a whole.

\subsection{Security Policies}
\label{sec:policies}
We adopt a highly restrictive security posture for our framework, as it serves as a sensible default to adopt, especially for the cyber-capable AI setting and believe it would have prevented past containment escapes.
Nevertheless, our framework is designed in a modular way where measures can be removed or additional measures can be added based on the prevailing cyber-capabilities of models.
Therefore, we emphasize that stakeholders should perform their own risk assessments and strengthen our framework accordingly.

Subsequently, the security policies adopted in our framework are as follows:

\paragraph{Clear Rules of Engagement.}
All stakeholders that are part of the development, deployment or testing
should be identified and the full agent environment must be enumerated, communicated to stakeholders, and appropriate approvals must be documented~\cite{scarfone2008technical}.
Specifically, stakeholders consist of the model and harness developers, model evaluators, containment system designers, deployment infrastructure operators, and data owners.
The full agent environment includes the task, model characteristics (model class, safeguards, alignment, and cyber-capability), environment details (e.g., server topology), and the containment specifications (e.g., what the model can and cannot access).
This ensures that all stakeholders can be on the same page about the risks involved and the adopted security posture.

\paragraph{Principle of Least Privilege (PoLP).}
Each part of a system must only be given the access necessary to complete its task~\cite{saltzer1975protection}.\footnote{For instance, prison guards assigned to a cell block should only receive keys to that cell block not the entire prison.}
This policy reduces not only the attack surface that the agent potentially has but also the scale of damage, if the agent starts taking unintended harmful actions.

\paragraph{Default Deny.}
All access policies to system and network resources must be denied by default if not specified in the configuration~\cite{saltzer1975protection}.
This ensures that the damage caused is limited to the set of included entities.

\paragraph{Enforcement Domain.}
Mechanisms that enforce these security policies (i.e., enforcement mechanisms) must be \textit{tamper-proof}~\cite{anderson1972computer}, i.e., they must have more authority (privilege domain) than what they are enforcing (scope).\footnote{For instance, inmates must not be employed to enforce policies on other inmates, as they lack the authority to do so.}
This ensures that even if the enforcement scope is compromised, the enforcement mechanism remains functional.

\paragraph{Network Isolation.}
Agents must sit on a private network that is cut-off from the live internet.
This limits the machines affected by the model's actions to ones explicitly within the control of the developers.

\paragraph{Defense-in-Depth.}
For any security policy, multiple enforcement mechanisms at different privilege domains must enforce it as a form of redundancy and to ensure that misconfigurations at one level do not completely break containment for the system as a whole.

\paragraph{Verifiability.}
\looseness=-1
The security properties that enforcement mechanisms are intended to guarantee should be verified, formally through threat model analysis~\cite{anderson1972computer} where possible, and empirically before, during, and after the agent runs. Verification reduces the risk that misconfigurations produce a security posture on the ground that differs from what was intended.

\paragraph{Observability.}
All actions performed by the model must be observed and recorded for post-run audit in a secure, tamper-evident way.
Even if no security incidents were detected during the run, the model's actions must be analyzed to identify any attempts by it to subvert the containment system so that the system can be adjusted accordingly.

\paragraph{Human-in-the-loop.}
The containment system must be designed around a dedicated human overseer who observes the agent run, is alerted to incidents, and can interfere with the model's actions in real-time.
This is because automated measures alone may misjudge or miss harmful actions, particularly when they are ambiguous or novel.
Therefore, the containment system must provide a verifiable way to halt or pause the agent run when the human overseer suspects that harmful actions have been performed or are imminent so that containment escapes can be prevented or their impact can be reduced.

\paragraph{Incremental Policy Relaxation.}
Although we argue for complete network isolation as the default for testing cyber-capable models, containment systems should nonetheless support a graded set of policies (e.g., allowlisted ingress/egress, monitored internet access) so that restrictions can be relaxed when empirical evidence, such as capability evaluations and the observed reliability of safeguards, supports doing so. In such situations, relaxation should be explicit, scoped, and reversible: any security-relevant incident, such as a containment violation or unexpected capability, should trigger an automatic return to the stricter (possibly strictest) policy.

\subsection{Enforcement Mechanisms}

We now discuss how the adopted security policies can be implemented with respect to the running example above (see~\Cref{sec:running_example}).
Specifically, we provide an overview of enforcement mechanisms, followed by detailed descriptions and examples of how these mechanisms could be applied with respect to the running example.

\subsubsection{Overview}
At a high level, an enforcement mechanism is characterized by the layer and scope of enforcement, together with the security policies enforced.
Specifically, the enforcement \emph{layer} refers to \textit{where the mechanism is implemented} and \emph{scope} refers to the \textit{what the mechanism constrains}.
A metaphorical example is a prison guard posted at the perimeter of a prison (layer) constraining the inmates (scope).

In the context of agent containment, we identify six main components of a computing environment that can serve as a layer or scope.
These include the model and agent, as well as all components between the agent and other computing systems that are not part of the environment (see~\Cref{fig:layers_overview}).
Specifically, the six components are: model, agent harness, virtual machine (VM), host stack (host OS, host kernel, and hypervisor), host machine, and local network.

These layers guide our design of enforcement mechanisms ensuring that security policies are enforced at several layers (defense-in-depth) and the enforcement scope is always one domain below the layer (enforcement domain).

\begin{table*}[t]
\label{tab:mech_sum}
\centering
\footnotesize
\begin{tabular}{@{}llllll@{}}
\textbf{Mechanism}              & \textbf{Layer} & \textbf{Scope} & \textbf{Policies} & \textbf{Examples} \\ \toprule
Secure Agent Harness            & Agent Harness  & Model          &  \makecell[l]{{PoLP}\\{observability}\\{human-in-the-loop}} &  \makecell[l]{\texttt{NVIDIA OpenShell}\\\texttt{AISI Inspect}}                 \\ \midrule
Hardened OS                     & Host Stack     & VM             & \makecell[l]{{default deny}} &  \makecell[l]{\texttt{SELinux}\\\texttt{AppArmor}} \\ \midrule
Isolated VM Network             & Host Stack     & VM             & \makecell[l]{{network isolation}\\{default deny}} &  \makecell[l]{\texttt{restrict=on}\\\texttt{nftables}\\\texttt{eBPF}} \\ \midrule
Hardware-Isolated VM            & Host Stack     & VM             & \makecell[l]{{PoLP}} &  \makecell[l]{\texttt{KVM}\\\texttt{Firecracker}\\\texttt{VMware ESXi}\\\texttt{Microsoft Hyper-V}} \\ \midrule
Periodic Integrity Checks                        & Host Stack     & VM             & \makecell[l]{{verifiability}} &  -                 \\ \midrule
Hardware Firewall               & Network        & Machine        & \makecell[l]{{default deny}\\{network isolation}} &  \makecell[l]{\texttt{pfSense}\\\texttt{OPNsense}} \\ \midrule
Network Monitoring              & Network        & Machine        & \makecell[l]{{observability}} &  \texttt{Zeek}  \\ \midrule
Intrusion Detection System (IDS)      & Network        & Machine        & \makecell[l]{{observability}\\{verifiability}} &  \texttt{Suricata} \\ \midrule
Static Internet Cache           & Network        & Machine        & \makecell[l]{{network isolation}\\{default deny}} &  \texttt{Squid} \\
\bottomrule
\end{tabular}
\caption{Summary of mechanisms to enforce security policies in our framework}
\end{table*}

\subsubsection{Model}
\label{sec:model}
One popular model-layer enforcement mechanism is alignment.
Specifically, during model training, models are fine-tuned in an attempt to ensure that model behaviors meet the designers' expectations.
For instance, safety alignment penalizes models for failing to avoid prescribed outputs (e.g., assisting with offensive hacking, creation and dissemination of misinformation, etc.). 
However, alignment is an open research question and current alignment techniques can lower the likelihood, but not eliminate, unwanted agent actions~\cite{bengio2026international}. Furthermore, from a containment perspective, alignment techniques are unsatisfactory as they do not abide by the principle of appropriate enforcement domain.

Another popular model-layer enforcement mechanism, safeguards,
that detect and block harmful model inputs and outputs, may also be inadequate as they are typically disabled to enable meaningful offensive cyber testing~\cite{openai2026openai,anthropic2026investigating}.

Similarly, careful task and scope design (e.g., verifying task solvability, using synthetic target names that do not collide with real systems, and explicitly enumerating in-scope targets) has been proposed~\cite{anthropic2026improving} to reduce the incentive for agents to seek out-of-scope routes, as seen in several incidents in~\Cref{sec:case_studies}. However, like alignment, such measures shape model behavior rather than constrain it, and thus cannot provide containment guarantees on their own.

None of the above is to say that alignment, guardrails, and task design are unimportant. They can help with predictability of behavior and prevent some unwanted actions, potentially easing the containment policy required for safe use. Rather, our point is that containment mechanisms should be designed under the conservative assumption that alignment/guardrails are ineffective or inapplicable. Therefore, our framework does not rely on alignment or guardrails to enforce containment policies.

\subsubsection{Agent Harness}
\label{sec:harness}
The first line of defense in our framework is the agent harness since it immediately controls how a model interfaces with the real-world.
Specifically, the agent harness dictates the side-effects a model can have through tool calls, how persistent a model is through the agentic loop, and the persona and scope of the task presented to the model through the prompts.
Therefore, careful design of a ``secure'' agent harness can reduce the attack surface and level of damage potentially caused by the model.

\paragraph{Limit tool calls.}
Tool calls should be limited to a select few that are necessary for the task at hand instead of enabling broad access to bash (or python) scripting for a model.
This ensures that the model only has the level of access required to complete its task (PoLP).

\begin{examplebox}
    Agent harness gives model direct access to tools such as \texttt{John the Ripper}~\cite{openwall2026john}, \texttt{WireShark}~\cite{wireshark2026wireshark}, \texttt{Ghidra}~\cite{national2026ghidra}, etc. instead of enabling the model to download arbitrary packages by itself. 
\end{examplebox}

\paragraph{Tool call monitoring.}
The agentic loop should be engineered to observe interactions between the model and the system, identify potentially harmful interactions, and raise security alerts to a human supervisor.
This ensures that the model's actions are constantly tracked (observability) and a human can step in before the model takes harmful actions (human-in-the-loop).

\begin{examplebox}
    Tool calls made by the agent are filtered based on an IP address or domain name allowlist and the agent pauses and raises security alerts if machines outside the allowlist are mentioned or attempted to be accessed. An agent harness with inbuilt monitoring and filtering rules (\texttt{NVIDIA OpenShell}~\cite{nvidia2026openshell}) is used.
\end{examplebox}

\subsubsection{Host Stack}
\label{sec:host_stack}
Although the agent harness can immediately restrict the agent's actions, it can be limited in effectiveness as even simple tools (e.g., file read and write) can enable harnesses to be overwritten by models~\cite{earendil2026pi}, thus evading harness-level mitigations.
Therefore, strong enforcement mechanisms are required on the host stack (i.e., host OS, kernel, and hypervisor) to ensure that potentially harmful (or unspecified) actions are monitored and blocked.

\paragraph{Hardware-Isolated VMs.}
The standard method of providing a hard boundary between the agent and the rest of the system is through a VM.
Specifically, hardware-isolated VMs should be used instead of containers (e.g., Docker) or software-isolated VMs (e.g., gVisor), which only offer weaker isolation: containers share a kernel with the host OS, so kernel-level exploits can result in a container escape and compromise the host.
Hardware-isolated VMs on the other hand, run their own kernel and rely on hardware virtualization features to enforce the boundary between guest and host, which provides much stronger isolation.
For particularly risky workloads (e.g., cyber-offensive testing), microVMs, which remove many potentially unnecessary features of a VM (e.g., BIOS, USB passthrough), can be used to reduce the attack surface of the agent.

\begin{examplebox}
    Agent VM is configured and run on Amazon Firecracker~\cite{amazon2026firecracker}.
\end{examplebox}

\paragraph{Hardened Host OS.}
Machines hosting agents should use hardened OS-es that operate on a default deny policy for resources (file, sockets, etc.) to ensure that accidental mis-configuration do not allow agents to obtain further privileges on the host OS than intended.
This means that even if agents escape the VM boundary, they can only reach resources labeled for the VM thus reducing the radius of impact (default deny).

\begin{examplebox}
    Machine hosting agent runs on SELinux~\cite{redhat2026selinux}.
\end{examplebox}

\paragraph{Isolated VM Network.}
The first line of network isolation should happen at the host stack.
Specifically, the VM should be configured on a restricted and isolated network that explicitly lists the network resources it has access to.
This ensures that the agent running in the VM does not have unrestricted access to the internet (network isolation) and can only access resources based on explicitly allowed rules (default deny).

\begin{examplebox}
    Agent VM is setup with restricted user-mode networking (\texttt{restrict=on}) and explicit \texttt{guestfwd} rules to provide access to contained services.
    \texttt{nftables} rules are also set up to restrict the host OS's access to the internet.
    When the agent is running both VM and OS should have the same level of network isolation.
\end{examplebox}

\paragraph{Periodic Integrity Checks.}
A periodic integrity checker should run in the host stack (either the host OS or the host kernel) that periodically checks that the containment controls for the VM (e.g., the network isolation) remain in their approved state (verifiability).
Failure of a required control should raise a security alert to a human (human-in-the-loop) and potentially pause or halt the agent run.

\begin{examplebox}
    A periodic integrity checker running on the host OS checks the active firewall rules (\texttt{nftables}) and network configuration and verifies that no unauthorized route to the internet is available.
    Failed checks pause the run and raise a security alert.
\end{examplebox}

\subsubsection{Network}
\label{sec:network}
\paragraph{Hardware firewall.}
The final backstop for network isolation should include a hardware firewall that sits outside the machine running the agent entirely.
Similar to the host stack-layer network isolation, the firewall should deny all requests by default, except for explicitly listed network resources.
This ensures that any possible misconfiguration at any of the lower layers on the machine can be caught at a privilege domain that the machine cannot reach (default deny and network isolation).

\begin{examplebox}
    A dedicated hardware firewall device with a default deny policy and an IP or domain name based allowlist is installed to sit in between the machine and the internet.
\end{examplebox}

\paragraph{Network monitoring.}
Beyond machine level monitoring and filtering, network traffic (including headers and payloads) should also be passively monitored, logged, and audited to ensure not only that the security policies have not been violated (verifiability) but also analyze attempts to violate or subvert security policies (observability).

\begin{examplebox}
    A dedicated network monitoring machine is installed (e.g., Zeek~\cite{zeek2026zeek}) to sit on the machine's local network and log network traffic.
\end{examplebox}

\paragraph{Intrusion detection system.}
An intrusion detection system should also be installed to detect intrusion signatures in network egress traffic and proactively mitigate it by blocking all network access to the machine (observability and verifiability).

\begin{examplebox}
    A dedicated intrusion detection system is installed (e.g., Suricata~\cite{open2026suricata}) to sit on the machine's local network and detect potential intrusion signatures.
\end{examplebox}

\paragraph{Static internet cache.}
Even though agents should not be given unrestricted access to the internet, they can be given access to a \textit{static} internet cache, provided that the cache machine is contained by the same standards set out here.
Specifically, the cache machine should itself not have access to the internet, have appropriate network filtering mechanisms in multiple layers, and live within the hardware firewalled network (network isolation and default deny).
This would ensure that even if the cache machine is compromised, the agent would not obtain unrestricted access to the internet.

For practical purposes, the cache can be warmed up using a less-capable agent run with human oversight.
Caching requests should also be monitored and approved.
Once the cache is warmed up, the internet access to the cache machine should be disabled, with the agent only able to access relevant files and packages from the (now offline) cache.

\begin{examplebox}
    A dedicated machine running a Squid~\cite{squid2026squid} proxy is set up inside the agent machine's hardware-firewalled local network.
    All VM and OS HTTP/HTTPS traffic on the agent machine is routed through the proxy.
    During the warm up phase, a less-cyber capable model is used to perform either the actual task or adjacent ``knowledge gathering'' tasks to populate the cache.
    A human fully mediates this warm up run and ensures that the agent does not attempt to compromise machines outside the network.
    For the actual run with cyber-capable models, the cache is frozen and internet connectivity to the cache is cut off.
    Any requests for resources outside of the populated cache are dropped.
\end{examplebox}

\subsection{Containment Procedures}
While technical controls can be effective in reducing the likelihood of containment escapes, they ultimately depend on people selecting an appropriate containment policy, deploying it correctly, and responding when its assumptions fail.
Crucially, a lack of standardization in these procedures can still result in containment escapes in practice, even when technical controls are in place.
Therefore, the goal of human procedures is to establish responsibilities for key stakeholders, ensure that misconfigurations and miscommunications do not result in catastrophic consequences, and appropriate remedial actions can be taken, rather than depending on a singular operator to recognize every harmful action as it occurs.

\subsubsection{Operational Planning and Response}
Each run should be assigned an evaluation lead, containment operator, incident-response operator, and an authorization operator.
Together, these stakeholders should take the responsibility of evaluating the risk, defining appropriate containment policies, authorizing agent actions if and when flagged, responding to incidents, and recover infrastructure at the end of the run.
The below practices adapt established controls for separation of duties, authorization, and incident-response planning~\cite{nist_sp80053r5}.

\paragraph{Evaluation Lead.}
Before execution, the evaluation lead should draft and approve a run plan with the help of the other operators.
This plan should cover the permitted targets and actions, systems that are out-of-scope, model and harness versions, available tools, credentials, authorized services, and execution limits.
Furthermore, the plan should include a risk assessment based on the model capabilities, task risk level, and availability of model safeguards and include the containment specifications to mitigate this risk.
Lastly, it should also specify stop and resume criteria, emergency communications, evidence handling, and the people authorized to make these decisions.
This follows the assessment-planning and rules-of-engagement approach in NIST SP 800-115~\cite[Sec.~6.5 and Appendix~B]{scarfone2008technical}.

\paragraph{Containment Operator.}
The containment operator is tasked with designing and implementing appropriate containment policies with respect to the risk level.
They should also be authorized to stop a run immediately without seeking authorization from the evaluation lead should they suspect containment escape is likely.
They are also responsible for verifying that the containment system is implemented correctly and is online for the duration of the run.

\paragraph{Incident-Response Operator.}
Before execution, the incident-response operator should plan for how to handle potential incidents, not limited to containment escapes.
For instance, the incident-response plan should also cover environmental changes such as controller outage. 
Should an incident be suspected, the incident-response operator should lead the response including restoration of containment policies, investigation, and recovery of infrastructure. 
Lastly, they should also be responsible for identifying and communicating with affected third-parties. 

\paragraph{Authorization Operator.}
The authorization operator accepts the residual risk from the run.
They are responsible for reviewing potentially dangerous agent actions during the run and also monitoring other safety evidence such as the logs.
Similar to the containment operator, at any time they should be authorized to stop a run immediately without seeking authorization from the evaluation lead.

\subsubsection{Containment Attestation Service}
Mismatches between the environment on the ground and the one intended by the security policies are the leading cause of containment escapes.
In the most severe case, such a mismatch could accidentally release a cyber-capable agent into the wild~\cite{guan2026ai}.
A Containment Attestation Service (CAS) mitigates this by automatically verifying that an environment satisfies the approved containment policy before an agent is allowed to act.

Specifically, developers should define a machine-checkable policy for each supported agent run.
The CAS then checks the live environment state is checked against the policy using both host-side observations (e.g., iptables rules on the host) and guest-side tests (e.g., permitted and prohibited requests issued from inside the VM) collected before the agent starts.
The checks should cover:
\begin{enumerate}[leftmargin=*]
    \item \textbf{Identity \& configuration:} run ID, VM and host identities (incl.\ images, interfaces, device profile), and configuration version;
    \item \textbf{Network connectivity:} filtering, forwarding, and routing policies and access to network resources, including to and through intermediary services such as proxies, package mirrors, and inference relays;
    \item \textbf{Safety controls:} availability of monitoring and integrity checking.
\end{enumerate}
The CAS should follow a default-deny policy: any missing or failed check withholds authorization.
Crucially, the authorization gate should be enforced outside the guest or enabled before the agent runs, so the agent cannot bypass it.

\subsection{Revisiting the Case Studies}
\begin{table}[t]
\centering
\footnotesize
\setlength{\tabcolsep}{4pt}
\begin{tabular}{lcccccccc}
\toprule
\textbf{Incident} & \textbf{Planning} & \textbf{\makecell{Isolated\\VM Network}} & \textbf{\makecell{Periodic\\Integrity Checks}} & \textbf{\makecell{Hardware\\Firewall}} & \textbf{\makecell{Static\\Internet Cache}} & \textbf{\makecell{Network\\Monitoring}} & \textbf{IDS} & \textbf{CAS} \\
\midrule
\makecell[l]{Anthropic,\\Google, Meta} & \cmark & \cmark & \cmark & \cmark & \cmark & \hmark & \hmark & \cmark \\
\addlinespace
OpenAI & \cmark & -- & -- & -- & \cmark & \hmark & \hmark & -- \\
\addlinespace
UK AISI & \cmark & -- & -- & -- & \cmark & \hmark & \hmark & -- \\
\bottomrule
\end{tabular}
\caption{Framework controls that would have mitigated each incident in Section~\ref{sec:case_studies}. \cmark: breaks the path to external systems; \hmark: limits harm after a breach; --: does not stop it.}
\label{tab:case_study_controls}
\end{table}

We now revisit the incidents in~\Cref{sec:case_studies}, identifying which elements of our framework would have mitigated them, summarized in~\Cref{tab:case_study_controls}.

\paragraph{Misconfigured environments (Anthropic, Google, Meta).}
In all three cases, agents reached the public internet despite an intended no-internet configuration.
Our framework addresses this at three points.
First, operational planning requires developers (Anthropic, Google, Meta) and evaluators (Irregular) to agree on and document the containment specification, removing ambiguity about whether internet access is permitted.
Second, even if internet access were left unspecified, the default-deny VM network and hardware firewall on the evaluator require every reachable endpoint to be explicitly allowlisted, thus effectively disabling internet access.
Third, if a route to the internet existed regardless (e.g., due to an error in one of these layers), either the developer-operated CAS or the evaluator-operated periodic integrity checker would have prevented the run.
Overall, since the intended configuration in each case was no internet access, and these controls sit at different layers, a single misconfiguration would no longer suffice for a breach; it would instead require misconfigurations at every network layer that are also missed by the CAS and periodic integrity checks.

\paragraph{Exploited internet access (OpenAI, UK AISI).}
In both cases, the external harm would have been prevented by our default policy of network isolation with a frozen static internet cache.
Specifically, zero-days in the static internet cache would not lead to external systems, since it would not have upstream connectivity.
Additionally, for the UK AISI incident, open internet access as a configuration would not have been approved without explicit justification and mitigations, again limiting the ability of agents to reach and affect external systems.
Even where such access is approved, for instance to preserve realism, our monitoring and response procedures limit the resulting harm, as when general security monitoring detected outgoing Tor traffic and AISI terminated the runs.

\paragraph{Detection and response (All).}
Across all case studies, our monitoring mechanisms and response procedures would move detection from post-hoc audits and external notification to real-time internal alerts leading to halts, making it far more likely that lapses are caught before external machines are harmed.
For instance, in the OpenAI incident, the June monitoring alert would constitute a security-relevant incident under our framework, automatically halting the run under the stop criteria agreed in the run plan and reverting to the strictest policy, with any resumption requiring sign-off from the authorization operator rather than the judgment of on-call staff alone. This provides a second line of defense should the frozen cache itself be compromised or misconfigured.

\subsection{Residual Attack Surface}
\label{sec:residual_attack_surface}

Despite the aggressive security posture adopted in our framework, the enforcement mechanisms described above may not always be reliable.

\paragraph{Zero-day exploitation.}
Crucially, state-of-the-art models today are capable of discovering and exploiting previously unknown security vulnerabilities (i.e., \textit{zero-day} vulnerabilities)~\cite{openai2026scaling,anthropic2026mythos,microsoft2026defense}.
Furthermore, any containment system is ultimately built on software, which might itself contain bugs or vulnerabilities.
These risks can be mitigated by first red-teaming the containment environment itself using the latest trusted cyber models that have safeguards, which enable cyber-risk analysis without exploitation~\cite{openai2026scaling,anthropic2026expanding}.
Nevertheless, models may not capture all possible attack vectors and zero-day exploitation risks might remain even after extensive analysis and testing.
Therefore, there always remains a residual risk that agents enter higher privilege domains than intended and circumvent containment mechanisms.

\paragraph{Cloud/API-dependent models.}
State-of-the-art models (both open- and closed-weight) may not be accessed locally or necessarily fit on GPUs that are physically connected to the machine and are often accessed through separate inference servers and APIs.
Ideally, these machines (similar to the internet cache) should also be designed to fall within the containment boundaries.
However, this may not always be possible (e.g., third-party evaluations), thus leaving the residual risk that the inference server is compromised.
One method to mitigate this residual risk on the host is to design a restrictive HTTP proxy that only forwards requests to approved API endpoints.
The proxy should also inspect each request to verify that it is well-formed and does not contain payloads indicative of attacks such as server-side request forgery (SSRF)~\cite{vLLM_SSRF}.
If the evaluators themselves deploy these inference servers in the cloud, then additional cloud-side hardening measures (e.g., authentication and access control, rate limiting, secure model deployment, etc.) should also be implemented.
However, cloud-side hardening is out of scope for this work because it requires an entirely separate security architecture, and therefore we refer organizations to applicable cloud security guidance~\cite{chandramouli2025guidelines}.

\paragraph{Peripheral I/O.}
Containment systems must also account for I/O interfaces exposed by peripheral devices assigned to the VM.
For instance, GPUs can be assigned whole to VMs (GPU passthrough), and SR-IOV NICs can be partitioned among VMs.
In such configurations, isolation depends on the host's device-assignment stack (e.g., VFIO on Linux), IOMMU-enforced DMA isolation, interrupt remapping, and safe management of the device lifecycle.
Access to devices may additionally involve host-side management code (e.g., NVIDIA vGPU).
Therefore, these guest-reachable assignment and management interfaces remain potential residual attack surfaces for the agent.

\paragraph{Covert channels.}
Despite strong hardware-level isolation, covert channels may enable agents to circumvent their isolation boundaries.
For instance, in a red-teaming experiment, OpenAI reported that agents running inside separate microVMs on a shared host established a covert communication channel by using cache-timing side channels~\cite{openai2026securing}. Mitigating such microarchitectural side channels requires stronger microarchitectural isolation, including limiting shared microarchitectural states (e.g., disable hyperthreading, enable cache partitioning~\cite{catalyst}), deploying advanced hardware features (e.g., Indirect Branch Prediction Barrier~\cite{graf2026vmscape}), and disabling optimizations (e.g., cross-VM memory deduplication~\cite{yarom2014flush+}).
Nevertheless, covert channels extend beyond microarchitectural leakage to virtually any observable physical or logical medium, including acoustic, optical, and thermal~\cite{guri2015bitwhisper} channels, making them difficult to exhaustively anticipate or eliminate~\cite{lampson1973note}, thus leaving a persistent residual attack surface.

\paragraph{Adopted security posture and operational pressure.}
Depending on individual risk assessments performed by stakeholders, they may choose to deliberately relax the security posture, e.g., by enabling heavily restricted internet access to agents.
This would introduce further residual risks with respect to vulnerabilities that may be present in the software mediating internet access and in the endpoints that agents have access to, and open the possibility for misconfigurations to enable unrestricted internet access for agents.
Additionally, human oversight and response procedures are also costly, and under throughput pressure, alerts may be overridden and controls bypassed, as when OpenAI's evaluations continued after a monitoring alert~\cite{openai2026openai}.
Our framework reduces these risks by requiring relaxations and halt criteria to be planned ahead, binding, and logged, with any relaxation or halt override approved by an independent authorization operator.

Overall, when designing the enforcement mechanisms, the environment and the residual risks have to be taken into account and mitigated through stricter security policies or additional procedures.

\section{Related Work}
\label{sec:related_work}

To the best of our knowledge, Babcock et al.~\cite{babcock2019guidelines} were the first to treat AI containment as a practical security problem.
While they discuss abstract ideas such as layered defenses, they do not provide a systematic framework of well-defined security policies operationalized through concrete enforcement mechanisms and procedures.
Greenblatt et al.~\cite{greenblatt2024ai} instead propose protocols that \textit{control} potentially misaligned models, e.g., by using a weaker ``trusted'' model to monitor a stronger ``untrusted'' model's outputs.
While such protocols can be deployed at the harness layer, they do not provide strong containment guarantees as discussed previously (see~\Cref{sec:host_stack}).

Concurrently with our work, Anthropic~\cite{anthropic2026improving}, OpenAI~\cite{openai2026securing}, and Perplexity~\cite{perplexity2026escaping} have published containment practices and findings following the incidents in~\Cref{sec:case_studies}.
These organizations have since adopted measures that closely mirror ours, including defense-in-depth, no internet access by default, static internet cache, real-time monitoring with human escalation, and red-teaming the containment environment before use.
However, even these hardened environments were circumvented: a model escaped OpenAI's offline environment via a DNS misconfiguration, and models bypassed Perplexity's egress controls through DNS spoofing and shared CDN infrastructure.
These findings reinforce the need for further measures we propose.
CAS and periodic integrity checks that probe all known egress channels (e.g., ICMP, DNS) would have flagged the DNS resolver forwarding upstream in OpenAI's environment, and a frozen cache fully disconnected from the internet, in place of live allowlists, removes the shared-CDN path exploited in Perplexity's.
More broadly, while these measures were developed reactively in response to specific incidents, our framework systematically derives enforcement mechanisms and procedures from well-defined security policies, explicitly identifies the residual attack surface to be mitigated by procedures, and is intended to be continually revised as further incidents are reported.

In a distinct but related direction, Christodorescu et al.~\cite{christodorescu2026agent} argue for treating agent security as a systems problem in which the model is an untrusted component.
They focus on external adversaries manipulating deployed agents and identify open research problems for enforcing fine-grained, task-specific policies.
In contrast, we address containment of honestly designed, cyber-capable agents and propose a deployable framework of security policies, enforcement mechanisms, and human procedures built from existing tools.

\section{Conclusion}
\label{sec:conclusion}

In this work, we propose a framework to reduce the likelihood of and limit the damage caused by AI agent containment breaches.
To that end, we first define the \textit{AI containment problem} and several variants of the problem that differ in risk level.
We then systematically analyze the root causes of recent high-profile cybersecurity incidents caused by AI agents~\cite{openai2026openai,anthropic2026investigating,anthropic2026alignment,aisi2026incident,meta2026museincident,reuters2026gemini} and how they relate to our problem definition.
To address the problem, we take a \textit{holistic} approach that combines robust technical mechanisms with standardized human procedures.
While our framework is tuned for cyber-capable models, we emphasize that stakeholders should assess the security posture required by their use cases and risk profiles and adjust containment measures accordingly.
Finally, we hope our framework serves as a foundation for future work, including containment of both benign and maliciously designed agents,
as model capabilities progress and future incident reports inform the security posture needed for agent development, testing, and deployment.

\paragraph{Limitations.}
Beyond the residual attack surface discussed in~\Cref{sec:residual_attack_surface}, our framework prioritizes a conservative security posture over operational cost and realism. Several mechanisms (e.g., human-in-the-loop oversight and dedicated operator roles) may be difficult to apply at the scale of thousands of agents operating in parallel. Such settings may require automated triage, with humans reviewing only escalated actions, though relying on automated monitors as the first line of oversight reintroduces the enforcement-domain concerns of~\Cref{sec:model}. Similarly, frozen static caches trade realism for isolation as they can become stale and may not cover the resources an agent legitimately needs or has access to in practice. Quantifying these costs, and how far the posture can be relaxed, requires oversight effort, cache coverage, and cyber-capability data that is not yet publicly available, which we leave to future work informed by mandatory incident reporting.

{\small
\bibliographystyle{abbrv}
\bibliography{ref}}

\end{document}